\documentclass[twocolumn, twocolappendix]{aastex631}

\usepackage[utf8]{inputenc}
\usepackage{longtable}
\usepackage[flushleft]{threeparttable}
\usepackage{tabularx}
\usepackage{multirow}
\usepackage{graphicx}
\usepackage{amsmath,amssymb, fixmath}
\usepackage{xcolor}
\usepackage{makecell}  
\usepackage{color,colortbl}
\usepackage{epstopdf}
\usepackage{hyperref}
\usepackage{url}
\usepackage{subfigure}
\usepackage{rotating}
\usepackage{subfigure}
\usepackage{enumitem}\setlist[description]{font=\textendash\enskip\scshape\bfseries}
\usepackage{enumitem} \SetLabelAlign{parleft}{\parbox[t]\textwidth{#1}}
\usepackage[normalem]{ulem}
\usepackage[multiple]{footmisc}
\usepackage{enumitem}
\usepackage{bigints}
\usepackage{soul}
\usepackage{etoolbox}
\usepackage{booktabs}
\usepackage{ulem}

\makeatletter
\patchcmd{\@footnotetext}{\footnotesize}{\scriptsize}{}{}
\makeatother

\makeatletter
\newcommand\footnoteref[1]{\protected@xdef\@thefnmark{\ref{#1}}\@footnotemark}
\makeatother

\graphicspath{{Figures/}}

\definecolor{Gray}{gray}{0.9}
\definecolor{orange}{rgb}{0.9,0.5,0}
\definecolor{navyblue}{RGB}{0,0,128}
\definecolor{darkbrown}{RGB}{101,67,33}
\definecolor{darkmagenta}{RGB}{139,0,139}

\newcommand{\beq}{\begin{equation}}
\newcommand{\eeq}{\end{equation}}
\newcommand{\bdm}{\begin{displaymath}}
\newcommand{\edm}{\end{displaymath}}
\newcommand{\T}[1]{\tilde{#1}}

\newcommand{\orcid}[1]{\href{https://orcid.org/#1}{\textcolor[HTML]{A6CE39}{\aiOrcid}}}

\begin{document}
\title{Early UV follow-up of gravitational wave events with the Ultraviolet Transient Astronomy Satellite}

\author[0000-0002-9108-5059]{R. Weizmann Kiendrebeogo}
\affiliation{Universit\'e Paris-Saclay – CEA – Irfu, F-91191 Gif-sur-Yvette, France}
\affiliation{Laboratoire de Physique et de Chimie de l’Environnement, Université Joseph KI-ZERBO, Ouagadougou, Burkina Faso}
\affiliation{Université Côte d’Azur, Observatoire de la Côte d’Azur, CNRS, Laboratoire Artemis, 06300 Nice, France}
\author[0009-0000-9360-4759]{Sydney C. Leggio}
\affiliation{Minnesota Institute for Astrophysics, University of Minnesota, Minneapolis, MN 55455, USA}
\affiliation{School of Physics and Astronomy, University of Minnesota, Minneapolis, MN 55455, USA}

\author[0009-0005-4029-2508] {Athena R. Devashish}
\affiliation{School of Physics and Astronomy, University of Minnesota, Minneapolis, MN 55455, USA}
\author[0000-0001-7129-1325]{Felipe Fontinele Nunes}
\affiliation{School of Physics and Astronomy, University of Minnesota, Minneapolis, MN 55455, USA}

\author[0009-0005-6643-1473]{Sofia Bisero} 
\affiliation{Universit\'e Paris-Saclay – CEA – Irfu, F-91191 Gif-sur-Yvette, France}
\author[0009-0003-0039-0483]{Bernardo Cornejo Avila}
\affiliation{Universit\'e Paris-Saclay – CEA – Irfu, F-91191 Gif-sur-Yvette, France}
\author[0000-0002-8262-2924]{Michael W. Coughlin}
\affiliation{School of Physics and Astronomy, University of Minnesota, Minneapolis, MN 55455, USA}
\author[0000-0001-5180-2845]{Ilja Jaroschewski}
\affiliation{Universit\'e Paris-Saclay – CEA – Irfu, F-91191 Gif-sur-Yvette, France}
\author[0009-0008-5788-3584]{Filip Novotny} \affiliation{Department of Theoretical Physics and Astrophysics, Faculty of Science, Masaryk University, Kotl\'{a}\v{r}sk\'{a} 2, Brno, 611~37, CZ}
\affiliation{Astronomical Institute of the Czech Academy of Sciences, 251\,65~Ond\v{r}ejov, Czech Republic}
\author[0000-0003-1500-6571]{Fabian~Sch\"ussler} \affiliation{Universit\'e Paris-Saclay – CEA – Irfu, F-91191 Gif-sur-Yvette, France}
\author[0000-0001-9898-5597]{Leo P. Singer}
\affiliation{Astrophysics Science Division, NASA Goddard Space Flight Center, Greenbelt, MD 20771, USA}
\affiliation{Joint Space-Science Institute, University of Maryland, College Park, MD 20742, USA}

\correspondingauthor{R. Weizmann Kiendrebeogo}
\email{weizmann.kiendrebeogo@oca.eu}

\begin{abstract}
The first hours after a neutron-star merger are expected to carry distinctive signatures of kilonova emission, yet this phase has never been observed in the ultraviolet. We present an independent forecast of how often the Ultraviolet Transient Astronomy Satellite (ULTRASAT) could capture it during the fifth gravitational-wave observing run (O5). We extend the Multi-Mission Multi-Messenger Observation Planning Toolkit scheduler to ULTRASAT, including its pointing constraints and the Earthshine and Cerenkov backgrounds of geostationary orbit, and apply it to simulated O5 detections of binary neutron star and neutron star--black hole mergers. For a GW170817-like kilonova with a mean absolute magnitude of $-16$ in the ULTRASAT band, observed between 15\,min and 6\,hr after the merger, our simulations find an observing plan for 4.3--6.5 events per year and give an expected 1.57--2.67 detected kilonovae per year, about 6 over O5, assuming one year per sub-period. Above $2000\,\mathrm{deg}^2$, which is the case for more than a third of the events, only about 2\% of the events lead to a detection. Scheduling UVEX with identical assumptions gives 1.5 times more detections. The gain comes mostly from compact localizations and grows with distance, while the two missions perform alike for the largest localizations. ULTRASAT would provide the only rapid ultraviolet coverage of gravitational-wave localizations before UVEX is launched.
\end{abstract}

\section{Introduction}
\label{sec:introduction}

Mergers of binary neutron stars (BNS) and neutron star--black hole (NSBH) systems can produce a kilonova (KN), a transient powered by the radioactive decay of heavy nuclei formed through $r$-process nucleosynthesis in the ejecta \citep{Li_1998, Metzger_2019}. Kilonovae emit from the ultraviolet (UV) to the infrared and are approximately isotropic, making them among the most accessible electromagnetic (EM) counterparts to gravitational-wave (GW) detections. Their light curves constrain the neutron star equation of state \citep{BaJu2017, MaMe2017, RaPe2018, CoDi2018, AnEe2018, Huth:2021bsp}, while a KN associated with a galaxy of known redshift turns the GW luminosity distance into a measurement of the Hubble constant \citep{2017, CoDi2019, CoAn2020, DiCo2020, Kiendrebeogo_2023}.

The first hours after the merger carry the most information about the ejecta, and this is the part of the light curve that has never been observed in the UV. Several mechanisms can power the early blue emission. Radioactive heating in lanthanide-poor material, cooling of ejecta shocked by a jet, and the decay of free neutrons in the fastest outer layers all predict a UV excess, but with different rise times and colors \citep{Nicholl_2017, Kasliwal_2017, Gottlieb_2018, Piro_2018, Arcavi_2018}. Distinguishing between them requires photometry within hours rather than days \citep{Dorsman_2023}. For GW170817/AT2017gfo  \citep{PhysRevLett.119.161101, Abbott_2017}, the only KN identified in coincidence with a GW detection, Neil Gehrels Swift Observatory (\emph{Swift}; \citealt{Gehrels_2004}) obtained its first UV point about 15\,hr after the merger \citep{evans2017swift}, when the UV emission had likely already peaked. Those observations still constrained the ejecta composition and energy budget \citep{Metzger_2019}, which shows the value of a measurement taken at the peak.

GW localizations make such observations difficult. In the simulated O5 detections used here, with the LIGO Hanford, LIGO Livingston, and Virgo network, the median 90\% credible area of BNS events is 1130--$1310\,\mathrm{deg}^2$, and only 1--5\% are localized to better than $20\,\mathrm{deg}^2$ \citep{kiendrebeogo_2026_22555949}. A narrow-field facility can reach great depth but must tile many pointings. A wide-field instrument covers the localization quickly but must still reach the depth required to detect a KN at several hundred megaparsecs. The best strategy depends on the field of view, the sensitivity, the localization, and the response time together. Quantifying this trade-off requires optimizing the follow-up of each GW event, rather than comparing fields of view or detection horizons in isolation.

The Ultraviolet Transient Astronomy Satellite \citep[ULTRASAT;][]{Sagiv_2014, shvartzvald2023ultrasat} is designed for this regime. From geostationary orbit, it images $204\,\mathrm{deg}^2$ at a time in the near-UV (NUV, 2300--2900\,\AA) and reaches 22.5\,AB\,mag at $5\sigma$ in 900\,s. More than half of the sky is accessible at any moment, and the observatory can be on target within 15\,min of an alert. 
Its KN performance has been characterized so far in terms of detection horizons \citep{shvartzvald2023ultrasat}. A horizon measures the reach of the instrument, but it does not say how many GW events can be observed to sufficient depth once the localization, pointing constraints, slew time, orbital geometry, and background are taken into account.

Answering this question requires an event-by-event scheduling framework. Several tools exist for GW follow-up, including \texttt{gwemopt}\footnote{\scriptsize\url{https://github.com/skyportal/gwemopt}}\citep{Coughlin_2018} and \texttt{tilepy}\footnote{\scriptsize\url{https://github.com/astro-transients/tilepy}} \citep{Seglar-Arroyo_2024}. Here we use the Multi-Mission Multi-Messenger Observation Planning Toolkit \citep[\texttt{M\textsuperscript{4}OPT};][]{Singer_2025}, which formulates the follow-up as a mixed integer linear program and optimizes the exposure time of each field instead of fixing it in advance. The objective is the probability of detecting the KN, integrated over the three-dimensional GW posterior and over a prior on the KN luminosity. \texttt{M\textsuperscript{4}OPT} was first applied to the Ultraviolet Explorer \citep[UVEX;][]{kulkarni2023scienceultravioletexploreruvex, Singer_2025}.

In this work we extend \texttt{M\textsuperscript{4}OPT} to ULTRASAT and forecast its early-UV follow-up yield during O5. We implement the ULTRASAT instrument model, its pointing constraints, and a generic grid of pointings that covers the whole sky. We extend the background model to geostationary orbit by adding Cerenkov emission from trapped electrons crossing the optics, with an open-source interface to the AE8 radiation-belt model\footnote{\scriptsize\url{https://github.com/m4opt/aep8}}, and Earthshine, calibrated against the ULTRASAT noise budget. We apply the scheduler to the public simulated O5 detections of \citet{kiendrebeogo_2026_22555949}. Finally, we schedule UVEX with the same events, the same source, and the same observing constraints, which makes the comparison between the two missions a controlled one.

For a GW170817-like counterpart with a mean absolute magnitude of $-16$, our simulations give an expected number of detected kilonovae per year $\lambda\simeq1.57$--2.67, or about 6 over O5, assuming one year per sub-period. Most detections come from localizations below $500\,\mathrm{deg}^2$ and distances below 500\,Mpc. UVEX detects 1.5 times more kilonovae under identical assumptions. Most of its advantage comes from compact localizations, and its relative advantage grows with distance.

Section~\ref{sec:schedule} describes the ULTRASAT model and the grid of pointings used in this work. Section~\ref{sec:m4opt} describes \texttt{M\textsuperscript{4}OPT}, the background model, the simulated GW events, and the simulation setup. Section~\ref{sec:results} presents the selected events and the expected rates. Section~\ref{sec:discussion} compares ULTRASAT with UVEX and discusses the limitations of the analysis. Section~\ref{sec:conclusion} summarizes the results.

\section{Facilities and ULTRASAT Mission Design}
\label{sec:schedule}

\subsection{Multi-Wavelength Context}
\label{subsec:facilities}

Several facilities will search for EM counterparts during O5. On the ground, the Zwicky Transient Facility \citep[ZTF;][]{Bellm_2019} covers $47\,\mathrm{deg}^2$ per pointing in $g$, $r$, and $i$, reaching $5\sigma$ limits of 21.7, 21.4, and 20.9\,mag, respectively \citep{Mouza_2021, Kiendrebeogo_2023}. The Vera C. Rubin Observatory \citep[Rubin;][]{Ivezic2019} covers $9.6\,\mathrm{deg}^2$ per pointing in six filters ($u$, $g$, $r$, $i$, $z$, and $y$) and reaches about 23.9--25\,mag per visit over the southern sky.

In space, UVEX will image simultaneously in the FUV (1390--1900\,\AA) and NUV (2030--2700\,\AA) over $12.25\,\mathrm{deg}^2$ and will carry a long-slit spectrograph \citep{kulkarni2023scienceultravioletexploreruvex, Criswell_2025, Singer_2025}. ULTRASAT instead covers $204\,\mathrm{deg}^2$ in a single NUV band and reaches 22.5\,AB\,mag at $5\sigma$ in 900\,s \citep{shvartzvald2023ultrasat}. The two missions therefore sit at different points of the trade-off between area, depth, spectral information, and launch date.

\subsection{ULTRASAT Mission Design}
\label{subsec:ultrasat-mission}

\begin{figure}[!htb]
    \centering
    \includegraphics[width=0.48\textwidth]{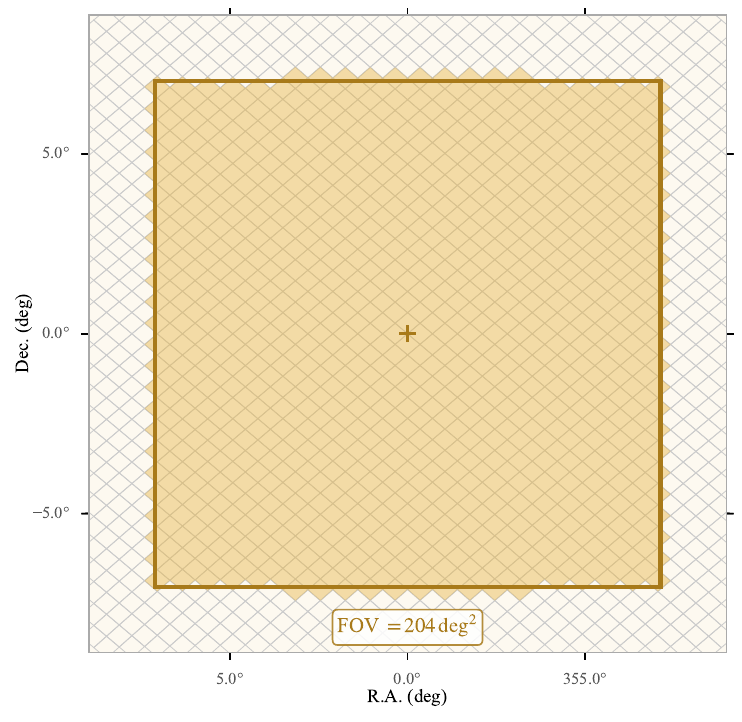}
    \caption{Footprint of the ULTRASAT field of view centred at $(\alpha, \delta) = (0^\circ, 0^\circ)$. The shaded region is the instantaneous $204\,\mathrm{deg}^2$ field of view, made of four $7.14^\circ\times7.14^\circ$ CMOS tiles arranged in a $2\times2$ mosaic. The grid shows HEALPix pixels at $n_\mathrm{side}=128$, about $0.21\,\mathrm{deg}^2$ each. The cross marks the boresight.}
    \label{fig:ultrasat-fov}
\end{figure}

ULTRASAT is a geostationary NUV observatory \citep{Sagiv_2014, shvartzvald2023ultrasat}. 
Its focal plane holds four back-illuminated CMOS sensors of $4738 \times 4738$ pixels with a $9.5\,\mu$m pitch, arranged in a $2\times2$ mosaic \citep{Asif_2021, shvartzvald2023ultrasat}. The plate scale is $5.4''\,\mathrm{pixel}^{-1}$ and the total field of view is $204\,\mathrm{deg}^2$. The PSF depends strongly on the distance from the optical axis, and its area-weighted full width at half maximum over the central $170\,\mathrm{deg}^2$ is $8.3''$. We adopt a single effective PSF area of $4\pi$ pixels over the whole field. We represent the focal plane in \texttt{M\textsuperscript{4}OPT} as a single $14.28^\circ\times14.28^\circ$ square. The small gaps between detectors have a negligible effect on the coverage.

Pointing is constrained by exclusion angles of $70^\circ$ from the Sun, $48^\circ$ from the Earth limb, and $35^\circ$ from the Moon \citep{shvartzvald2023ultrasat}. Within these constraints, more than half of the sky is accessible at any given time, and 42\% remains accessible for at least three hours. The observatory can reach a target within 15\,min of an alert. Slew times between fields are computed with the eigenaxis slew model of \texttt{M\textsuperscript{4}OPT}. Table~\ref{tab:ultrasat-parameters} lists the parameters adopted in the simulations.

\begin{table}[!htb]
\setlength{\tabcolsep}{0.12cm}
\centering
\caption{ULTRASAT parameters adopted in this work. The field of view is modeled in \texttt{M\textsuperscript{4}OPT} as a single $14.28^\circ \times 14.28^\circ$ square \citep{shvartzvald2023ultrasat}. The read noise is quoted as a root mean square (RMS), the published noise budget gives its square. The stray-light scaling is the ratio of the ULTRASAT off-axis rejection to that of \textit{HST}, calibrated so that the worst case over the sky and over one year, at the $48^\circ$ Earth-limb constraint, matches the stray-light allocation of the noise budget.}
\begin{tabular}{ll}
    \hline\hline
    \textbf{Parameter} & \textbf{Value} \\
    \hline\hline

    \multicolumn{2}{c}{Optical characteristics} \\
    \hline
    Field of view        & $4 \times 7.14^\circ \times 7.14^\circ$ \\
    Pixel scale          & $5.4''$\,pixel$^{-1}$                   \\
    Effective aperture   & 33\,cm                                   \\
    NUV imaging bandpass & 2300--2900\,\AA                          \\
    \hline

    \multicolumn{2}{c}{Detector and noise} \\
    \hline
    Effective PSF area          & $4\pi$\,pixel                      \\
    Read noise (RMS)            & $\sqrt{6}$\,e$^-$\,pixel$^{-1}$    \\
    Dark current                & 12\,e$^-$\,pixel$^{-1}$ per 300\,s \\
    Stray-light scaling         & 331                                \\
    Cerenkov suppression factor & 21                                 \\
    \hline

    \multicolumn{2}{c}{Exclusion angles} \\
    \hline
    Sun exclusion   & $70^\circ$  \\
    Moon exclusion  & $35^\circ$  \\
    Earth exclusion & $48^\circ$  \\

    \hline\hline
\end{tabular}
\label{tab:ultrasat-parameters}
\end{table}

\subsection{Grid of Pointings}
\label{subsec:skygrid}

\begin{figure*}[!htb]
    \centering
    \includegraphics[width=0.39\textwidth]{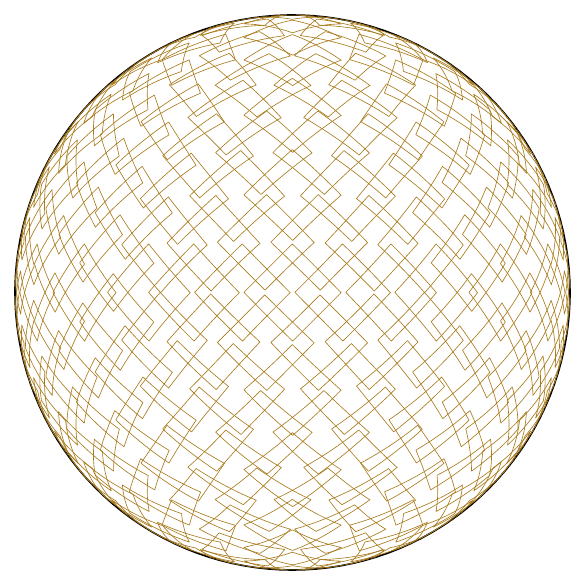}
    \includegraphics[width=0.6\textwidth]{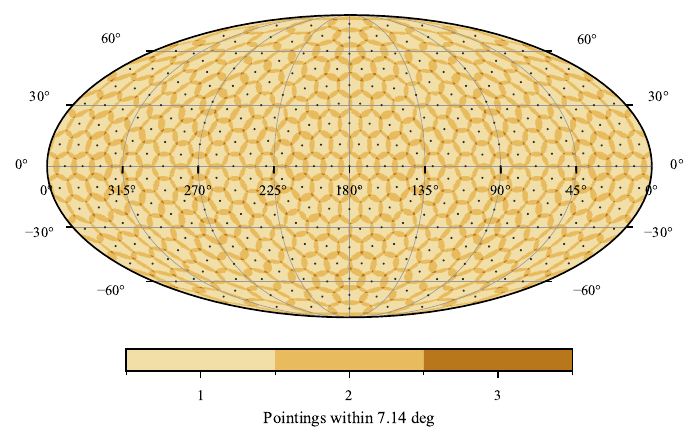}
    \caption{Generic grid of 362 ULTRASAT pointings used in the scheduling analysis. Left: square field of view of each pointing at a roll angle of $45^\circ$.  Right: number of grid centres within $7.14^\circ$, the radius of the circle inscribed in the field of view, at each position on the sky. The dots are the grid centres. Every position lies within $6.83^\circ$ of a centre, so the grid covers the sky at any roll angle.}
    \label{fig:skygrid}
\end{figure*}

\texttt{M\textsuperscript{4}OPT} selects the fields to observe from a finite list of candidate pointings. ULTRASAT can slew to any observable position after a target-of-opportunity trigger \citep{shvartzvald2023ultrasat}, so we use a generic grid built from the field of view alone. A circle of radius $7.14^\circ$ is inscribed in the $14.28^\circ$ square field. A grid whose centres lie within $7.14^\circ$ of every position therefore covers the whole sky at any roll angle. We use the smallest geodesic grid of \texttt{M\textsuperscript{4}OPT} that meets this condition. It contains 362 pointings, and every position on the sky lies within $6.83^\circ$ of a grid centre. Figure~\ref{fig:skygrid} shows the grid.

Each square field covers $204\,\mathrm{deg}^2$, so neighbouring fields overlap.
Because ULTRASAT has not yet launched, we approximate its orbit with the geostationary two-line element (TLE) set of GOES-17, retrieved on 2024 November 15.\footnote{\url{https://celestrak.org/NORAD/elements/weather.txt}}

\section{\texttt{M\textsuperscript{4}OPT}: Multi-Mission Multi-Messenger Observation Planning Toolkit}
\label{sec:m4opt}

\subsection{The Scheduling Problem}
\label{subsec:scheduling}

\texttt{M\textsuperscript{4}OPT} formulates the follow-up of a GW alert as a mixed integer linear program (MILP; \citealt{9781118166000, williams2013}). The decision variables specify which fields are observed, when, and for how long. The objective is the probability of detecting the KN, integrated over the three-dimensional GW posterior and over a prior on the absolute magnitude. Because exposure times are optimized rather than fixed, the scheduler can spend more time on fields with high extinction or with probability at large distance, and less on fields where a short exposure suffices.

Detection probabilities are computed with synthetic photometry \citep{2018ascl.soft11001S}, which \texttt{M\textsuperscript{4}OPT} accelerates with the symbolic algebra package \texttt{sympy} \citep{10.7717/peerj-cs.103, Singer_2025}. It combines the source spectrum with the instrument throughput and returns the limiting magnitude as a function of exposure time. The complete MILP formulation is given by \citet{Singer_2025} and is used here without modification. Similar optimization methods have been applied to astronomical scheduling in other contexts \citep{2014SPIE.9149E..0ES, Bellm_2019, 2022ApJ...935...87P, 2016A&C....15...90S, 2024AJ....167...33H}. The \texttt{M\textsuperscript{4}OPT} code is publicly available,\footnote{\url{https://github.com/m4opt/m4opt}} and we use version 4.0.1.

For ULTRASAT, the scheduler needs four mission-specific inputs. These are the field of view, the pointing constraints evaluated along the spacecraft ephemeris, the slew model, and the exposure-time calculator. We use the $14.28^\circ$ square of Section~\ref{subsec:ultrasat-mission}, the exclusion angles of Table~\ref{tab:ultrasat-parameters}, the eigenaxis slew model of \texttt{M\textsuperscript{4}OPT}, and the sensitivity model described below. The scheduler accounts for the time-dependent visibility of each field and for the slew time between consecutive pointings.

\subsection{Background and Sensitivity Model}
\label{subsec:background}

The exposure-time calculator requires a background estimate at each position and time. We model four background contributions and the Galactic extinction. Zodiacal light, Galactic diffuse emission, and Galactic extinction were already implemented in \texttt{M\textsuperscript{4}OPT} and validated for UVEX \citep{Singer_2025}. Earthshine and Cerenkov emission are added here to account for the geostationary environment.

\textbf{Zodiacal light}---We adopt the high-background spectrum from the \textit{HST}/STIS handbook \citep{2022A&A...666A.107S,2024JOSS....9.6648S} and scale its spatial dependence following \citet{Leinert_1998}.

\textbf{Galactic diffuse emission}---We use the \textit{GALEX}-based cosecant fits of \citet{Murthy_2014}, interpolated in wavelength between the FUV and NUV bands.

\textbf{Galactic extinction}---We adopt $R(V)=3.1$ \citep{2023ApJ...950...86G, 2024JOSS....9.7023G} and obtain $E(B-V)$ from the Planck dust map \citep{2016A&A...596A.109P}, accessed through \texttt{dustmaps} \citep{2018JOSS....3..695M}.

\textbf{Earthshine}---Sunlight reflected by the Earth enters the telescope off axis and becomes an important stray-light contribution near the $48^\circ$ Earth-limb constraint. We model the Earth as an extended source. Each surface element contributes according to the cosine of the solar incidence angle, and the illuminated portion visible from the spacecraft is integrated after weighting each element by the point-source transmittance at its off-axis angle.

The reference spectrum is the Earthshine spectrum measured $38^\circ$ from the limb with \textit{HST}/STIS \citep{Prichard_2022}. It includes both the solar spectrum and the terrestrial albedo. The off-axis transmittance is represented by a power law with index 3.3, calibrated against three \textit{HST} measurements between $24^\circ$ and $50^\circ$ from the limb. The integral is normalized to the geometry in which the reference spectrum was measured, so the model predicts changes in geometry rather than re-normalizing the spectrum independently at each pointing.

The remaining ULTRASAT-specific parameter is the ratio of its off-axis rejection to that of \textit{HST}. We adopt a value of 331. This value is chosen so that the worst case in the sky and over one year, evaluated with the $48^\circ$ Earth-limb constraint, matches the stray-light allocation of the ULTRASAT noise budget: $12\,e^-\,\mathrm{pixel}^{-1}$ per 300\,s \citep{shvartzvald2023ultrasat}.

\textbf{Cerenkov radiation}---Electrons trapped in the Earth's radiation belts can cross the fused-silica optics faster than the local phase velocity of light, producing Cerenkov radiation. This contribution is negligible in low Earth orbit but becomes relevant for a geostationary observatory. We translate the \textsc{Maat}v2 model \citep{Ofek_2014, 2018PASP..130g5002S, Ofek_2019} from MATLAB to Python and incorporate it into \texttt{M\textsuperscript{4}OPT}, using a geometric suppression factor of 21 for the ULTRASAT optical system. Integrated across the ULTRASAT bandpass, the resulting background is approximately half the zodiacal-light contribution. The implementation and validation are described in Appendix~\ref{sec:appendix-cerenkov}.


\subsection{Simulated GW Events}
\label{subsec:scenarios}

We take the GW events from the public observing-scenarios data set of \citet{kiendrebeogo_2026_22555949}, produced with the simulation pipeline of \citet{Kiendrebeogo_2023}.\footnote{\url{https://doi.org/10.5281/zenodo.22555949}} For each simulated detection, the data set provides the source parameters and a \texttt{BAYESTAR} sky map \citep{SiPr2016} with its distance posterior. We summarize here the assumptions that matter for the follow-up.

The binaries are drawn from the \texttt{PixelPop} model of the \emph{GWTC-5.0} population analysis \citep{gwtc5_catalog, gwtc5_population}. \texttt{PixelPop} describes the mass distribution of BNS, NSBH, and binary black hole (BBH) systems on a grid of mass bins, without imposing a parametric shape. It is the population adopted in the current IGWN observing-scenarios user guide,\footnote{\scriptsize\url{https://emfollow.docs.ligo.org/userguide/capabilities.html}} and we use it here for consistency with the public forecasts. Components below $3\,M_\odot$ are classified as neutron stars. Sources are distributed uniformly in comoving volume, at a constant merger rate.
For O5a, O5b, and O5c, the data set uses the projected sensitivities of the LIGO Hanford, LIGO Livingston \citep{PhysRevD.111.062002, LIGO_detector}, and Virgo \citep{Virgo_detector} (HLV) network. KAGRA \citep{KAGRA_detector} is not included in the network, because no projected O5 sensitivity has been published for it. The BNS inspiral range of each LIGO detector is 225, 273, and 295\,Mpc, and that of Virgo is 114, 114, and 145\,Mpc. They are computed from the LIGO O5 sensitivity curves of LIGO-T2500310\footnote{\scriptsize \url{https://dcc.ligo.org/LIGO-T2500310-v2/public}} and from the Virgo O5 curves \texttt{25115\_O5Tier1LowSensASD} for O5a and O5b and \texttt{25115\_O5Tier1HighSensASD} for O5c\footnote{\scriptsize \url{https://tds.virgo-gw.eu/?call_file=25115_O5Tier1LowSensASD.txt}}. Each detector is on independently with a 70\% duty cycle, and a signal is detected when its network SNR satisfies $\rho_\mathrm{net}\geq8$.

We follow up all BNS and NSBH detections, which gives 500, 688, and 787 simulated events in O5a, O5b, and O5c. About 70\% of them are NSBH systems. BBH mergers are excluded because they are not expected to produce a UV counterpart \citep{Metzger_2019}. Table~\ref{tab:gw-merger-rate} gives the corresponding annual detection rates. 

\begin{table}[!htb]
\renewcommand\arraystretch{1.3}
\setlength{\tabcolsep}{0.6cm}
\centering
\caption{Predicted annual GW detections with the HLV network and the \texttt{PixelPop} model of \emph{GWTC-5.0} \citep{gwtc5_population, kiendrebeogo_2026_22555949}. Intervals are 90\% credible and combine the log-normal merger-rate uncertainty with Poisson counting statistics. BBH systems are listed for context only and are not followed up here.}

\begin{tabular}{cccc}
    \hline\hline
    \textbf{Run} & \textbf{BNS} & \textbf{NSBH} & \textbf{BBH} \\
    \hline\hline
    O5a &$4^{+6}_{-4}$   &$9^{+12}_{-6}$   &$300^{+270}_{-140}$\\
    O5b &$7^{+9}_{-6}$   &$14^{+16}_{-9}$  &$440^{+390}_{-210}$\\
    O5c &$7^{+10}_{-5}$  &$18^{+19}_{-11}$ &$520^{+460}_{-250}$\\
    \hline\hline
\end{tabular}
\label{tab:gw-merger-rate}
\end{table}

\subsection{Kilonova Model and Simulation Setup}
\label{subsec:ultrasat-config}

\textbf{Kilonova model}---AT2017gfo reached about $-16$\,AB\,mag in the NUV \citep{CoDi2019b, KaAn2020}. A counterpart of this luminosity lies within the nominal ULTRASAT detection horizon out to about 240\,Mpc for a 15-min exposure and 400\,Mpc for a two-hour exposure \citep{shvartzvald2023ultrasat}. For comparison, the median distance of the simulated BNS detections is 390, 470, and 530\,Mpc in O5a, O5b, and O5c.

We adopt an absolute-magnitude distribution with mean $M_\mathrm{AB}=-16$ in the ULTRASAT band and standard deviation 1.3\,mag. At 400\,Mpc, the mean corresponds to an apparent magnitude of 22.0. The source spectrum is a blackbody at 8900\,K, fitted with \texttt{emcee} \citep{Foreman-Mackey_2013} to AT2017gfo about four hours after the merger, at a distance of 39.5\,Mpc \citep{Cantiello_2018}. As a reference, the ULTRASAT SNR calculator\footnote{\scriptsize\url{https://www.weizmann.ac.il/ultrasat/for-scientists/snr-calculator}} gives a limiting magnitude of 23.5 at $\mathrm{SNR} = 10$ for 6\,hr of exposure on a single field, and $\mathrm{SNR} = 37$ for a 22.0\,mag source under the same conditions. The scheduler shares the 6-hr window among all the fields needed to cover the localization, so the depth reached in each field is shallower.

\textbf{Detection threshold}---We adopt $\mathrm{SNR}=5$, the usual definition of the limiting magnitude in UV and optical transient surveys and the value used in the ULTRASAT sensitivity model \citep{shvartzvald2023ultrasat}. At this threshold the photometric uncertainty is 0.22\,mag, so a detection is also a usable measurement. With an effective PSF area of $4\pi$ pixels, an ULTRASAT image contains about $7\times10^6$ independent resolution elements, and a single $5\sigma$ threshold would admit about two Gaussian noise peaks per image. Requiring the source at the same position in two visits of the field reduces this to below $10^{-6}$ per field.

\textbf{Simulation setup}---We run \texttt{M\textsuperscript{4}OPT} on every BNS and NSBH event of the three O5 sub-periods. Observations start 15\,min after the merger, the published response time of ULTRASAT \citep{shvartzvald2023ultrasat}. We restrict the follow-up to the first 6\,hr, when the early UV emission is expected to be brightest. This window is a choice of our simulations, not a limit of the mission. Each field is visited twice, at least 30\,min apart, with a minimum exposure time of 300\,s. In every pixel, the scheduler combines the distance posterior of the GW localization with the absolute-magnitude distribution. It imposes no coverage requirement. The MILP is solved with CPLEX, with a limit of 6\,hr of computation per event; when the limit is reached, the best plan found so far is kept (Section~\ref{subsec:limitations}). The totals over O5 add one year of each sub-period, an assumption of our simulations. Table~\ref{tab:ultrasat-config} collects these values.

\begin{table}[h!]
\renewcommand\arraystretch{1.3}
\setlength{\tabcolsep}{0.25cm}
\centering
\caption{Simulation configuration for the ULTRASAT follow-up. The same configuration is used for UVEX in Section~\ref{subsec:uvex}, with the source magnitude converted to the UVEX NUV band.}
\begin{tabular}{ll}
    \hline\hline
    \textbf{Parameter} & \textbf{Value} \\
    \hline\hline
    Observing window          & 0.25--6\,hr after merger \\
    Visits per field          & 2, at least 30\,min apart \\
    Minimum exposure time     & 300\,s \\
    Detection threshold       & $\mathrm{SNR}=5$ \\
    KN absolute magnitude     & $\mathcal{N}(-16, 1.3)$\,AB \\
    KN spectrum               & 8900\,K blackbody \\
    Distance                  & GW posterior, per pixel \\
    Selection                 & $P_\mathrm{obj}\geq0.1$ \\
    Solver time limit         & 6\,hr per event \\
    Assumed duration of each sub-period & 1\,yr \\
    \hline\hline
\end{tabular}
\label{tab:ultrasat-config}
\end{table}

\section{Early UV Follow-up Results}
\label{sec:results}

\subsection{Selected Events}
\label{subsec:selection}

We select the events for which the scheduler finds a plan with objective value $P_\mathrm{obj}\geq0.1$. The objective value is the detection probability marginalized over the localization, the distance posterior, and the KN luminosity distribution. The threshold therefore asks whether a plan exists with at least a 10\% chance of detecting the counterpart. No cut is applied on luminosity distance or localization area.

\begin{figure*}[!htb]
    \centering
    \includegraphics[width=\textwidth]{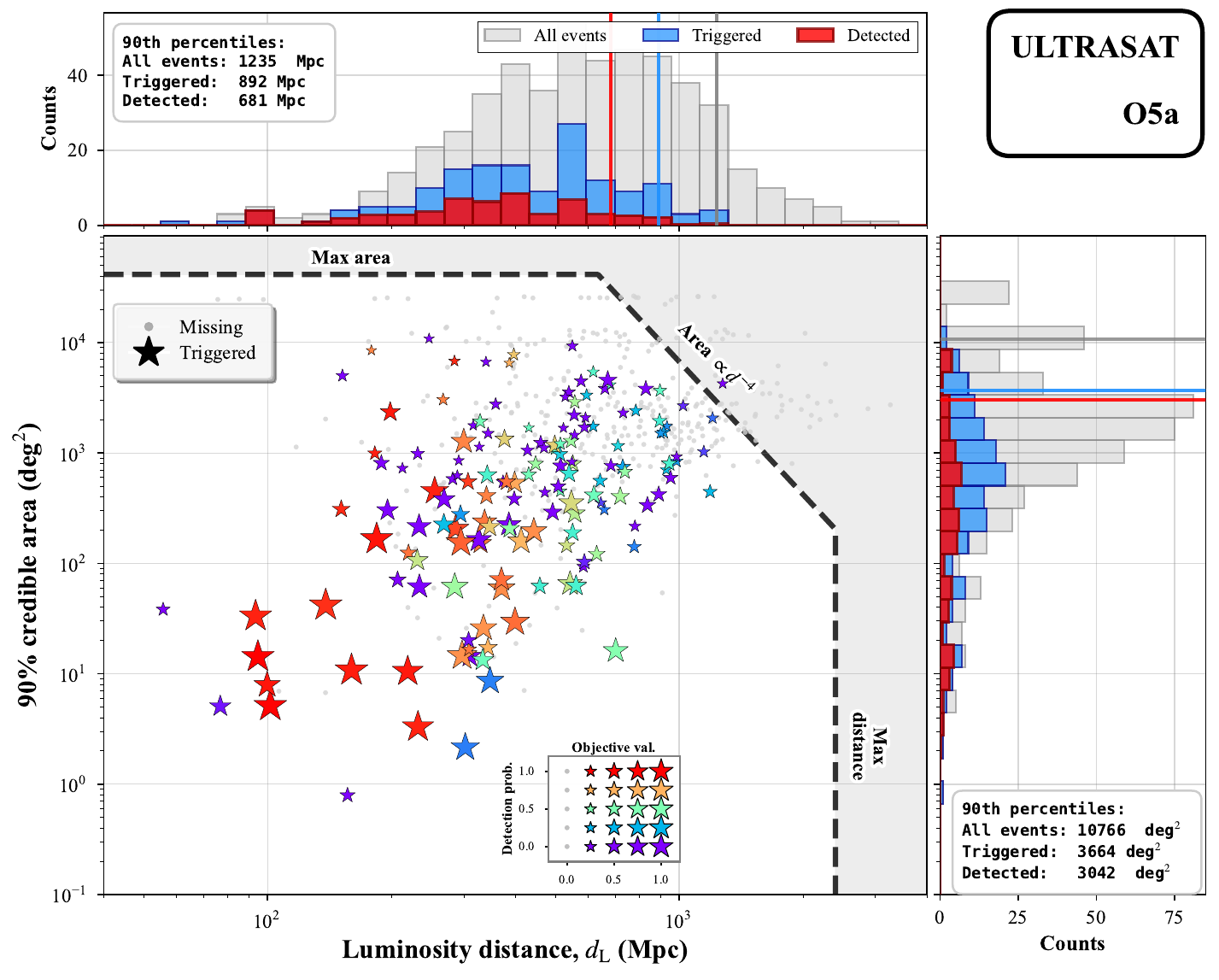}
    \caption{Simulated GW events of O5a and their selection for ULTRASAT follow-up with the generic grid. Each point is a BNS or NSBH merger. Grey points fall below the selection threshold $P_\mathrm{obj} = 0.1$. Stars are selected events, with size set by $P_\mathrm{obj}$ and colour by the known-position detection probability $P_\mathrm{det}^\mathrm{known}$. The dashed boundary is the analytic detectability limit of Eqs.~(2)--(4) of \citet{Singer_2025}. Its vertical segment is the largest distance at which the required depth can be reached, its horizontal segment the largest area that can be tiled in 6\,hr, and the diagonal joins them with the $A \propto d_\mathrm{L}^{-4}$ scaling of that limit. For ULTRASAT the horizontal segment lies above the area of the full sky. The side histograms show all, selected, and detected events, with their 90th percentiles. Equivalent figures for O5b and O5c are in Appendices~\ref{sec:appendix-O5b} and~\ref{sec:appendix-O5c}.}
    \label{fig:ultrasat_geodesic_event-selection-O5a}
\end{figure*}

Figure~\ref{fig:ultrasat_geodesic_event-selection-O5a} shows the result for O5a in the plane of luminosity distance and 90\% credible area. Grey points are events below the threshold. Stars are selected events; their size gives $P_\mathrm{obj}$ and their colour the known-position detection probability defined in Section~\ref{subsec:det_prob}. The dashed curve is the analytic detectability boundary of Eqs.~(2)--(4) of \citet{Singer_2025}, evaluated for ULTRASAT.

The 90th percentile of the distance distribution is 892, 786, and 833\,Mpc for the selected events of O5a, O5b, and O5c, against 1235, 1452, and 1787\,Mpc for all events. The 90th percentile of the localization area of the selected events is 3664, 1800, and $1682\,\mathrm{deg}^2$. Weighting each selected event by its detection probability lowers these values to 681, 589, and 683\,Mpc and to 3042, 1475, and $1341\,\mathrm{deg}^2$. Both quantities therefore limit the yield. Three factors decide whether an event is selected and detected. The first is visibility: the Sun, Earth, and Moon constraints exclude part of the localization during the 6-hr window, and only 42\% of the sky remains accessible for at least three hours (Section~\ref{subsec:ultrasat-mission}). The second is depth: beyond the vertical segment of the dashed boundary in Figure~\ref{fig:ultrasat_geodesic_event-selection-O5a}, the required depth cannot be reached. The third is area: a large localization must be shared among many fields, which lowers the depth reached in each.

Over O5, the fraction of GW events that lead to a detection falls from 33\% for areas below $100\,\mathrm{deg}^2$ to 5\% between 1000 and $2000\,\mathrm{deg}^2$, and from 38\% within 200\,Mpc to 9\% between 500 and 700\,Mpc (Figure~\ref{fig:det-bins}). Appendices~\ref{sec:appendix-O5b} and~\ref{sec:appendix-O5c} show the O5b and O5c distributions.

\subsection{Two Measures of Detection Probability}
\label{subsec:det_prob}

We use two detection probabilities, which answer different questions.

The first assumes that the position of the counterpart is known. Because the simulated events have known true positions, we can identify the longest observation covering the source, evaluate the corresponding limiting absolute magnitude, and compute
\begin{equation}
    P_\mathrm{det}^\mathrm{known} =
    \Phi\!\left(\frac{m_\mathrm{lim}^\mathrm{abs} - \mu_X}{\sigma_X}\right),
    \label{eq:pdet-known}
\end{equation}
where $\Phi$ is the standard normal cumulative distribution function, $\mu_X=-16$, and $\sigma_X=1.3$. The limiting magnitude includes Galactic extinction, zodiacal light, Galactic diffuse emission, Earthshine, and Cerenkov radiation, all evaluated at the true source position and spacecraft location. This definition follows \citet{Singer_2025}.

The second is $P_\mathrm{obj}$, the objective function maximized by the scheduler. It marginalizes over the GW localization instead of using the true position, and is therefore the quantity that decides whether an event can be followed.

The two quantities differ because of the localization. An event can have a high $P_\mathrm{det}^\mathrm{known}$ because its true position falls in a deeply exposed field, while its $P_\mathrm{obj}$ is lower because the probability is spread over a large area. The reverse also happens when the source lies in a part of the localization that the plan does not cover.

\subsection{Expected Rates}
\label{subsec:rates}

To convert the simulated counts into rates, we adopt the total compact binary merger-rate density of the \emph{GWTC-5.0} \texttt{PixelPop} model,
\begin{equation*}
\mathcal{R}_\mathrm{CBC}=68^{+71}_{-29}\,\mathrm{Gpc^{-3}\,yr^{-1}}
\end{equation*}
at 90\% credibility \citep{gwtc5_population}. We apply this rate to the whole simulated population, so the BNS and NSBH counts share the same relative uncertainty. We adopt a log-normal prior on the merger rate, with a width set by the quoted interval,
\begin{equation}
    \sigma_{\mathcal{R}} =
    \frac{\ln(\mathcal{R}^\mathrm{upper}/\mathcal{R}^\mathrm{lower})}
         {\Delta z_{90\%}},
    \label{eq:sigma_R}
\end{equation}
where $\Delta z_{90\%}\simeq3.29$ is the width of the central 90\% interval of a standard normal distribution.

For each sub-period $r$ and population $p$, the logarithm of the expected count is
\begin{equation}
    \mu_{r,p} = \ln \mathcal{R}_\mathrm{CBC}
              + \ln T
              - \ln \mathcal{R}_{\mathrm{sim},r}
              + \ln N_{r,p},
    \label{eq:mu}
\end{equation}
where $T=1\,\mathrm{yr}$ and $\mathcal{R}_{\mathrm{sim},r}$ is the effective rate of the simulation for sub-period $r$. For selected events, $N_{r,p}$ is the number of events above the selection threshold. For detected events, it is the sum of $P_\mathrm{det}^\mathrm{known}$ over those events.

We report the expected count $\lambda=\exp(\mu_{r,p})$, together with the median and 90\% credible interval of the distribution obtained by combining a Poisson likelihood with the log-normal rate prior \citep{PeSi2021, Kiendrebeogo_2023}. We quote $\lambda$ explicitly because the median of this distribution drops to zero when the expected count falls below about 0.7, as it does for some of the per-class detection counts.

Table~\ref{tab:ultrasat-geodesic-selected-detected-1yr} gives the results. In our simulations, ULTRASAT selects $\lambda=4.29$, 5.36, and 6.49 events per year in O5a, O5b, and O5c, and detects 1.57, 2.07, and 2.67 kilonovae per year. Over O5, this amounts to 16.15 selected events and 6.31 detections, of which 2.90 come from BNS and 3.41 from NSBH mergers. The NSBH part is an upper limit, because we assume that every NSBH merger produces a kilonova (Section~\ref{subsec:limitations}). Between 37\% and 41\% of the selected events lead to a detection, about 10\% of the BNS and NSBH mergers detected in GWs.

The yield grows more slowly than the GW sample. From O5a to O5c, the number of BNS and NSBH detections increases by a factor of 1.91, while the ULTRASAT detections increase by a factor of 1.7. Most of the difference arises between O5a and O5b, where the GW sample grows by 59\% but the ULTRASAT detections by only 31\%. In O5b the LIGO ranges increase by 21\% while Virgo is unchanged. The additional events are therefore more distant, with a median distance rising from 588 to 655\,Mpc, without a better triangulation, and the median 90\% area of the BNS and NSBH sample grows from 1542 to $1567\,\mathrm{deg}^2$. In O5c, Virgo improvement brings the median area down to $1294\,\mathrm{deg}^2$, and the ULTRASAT detections grow by 29\%. The ULTRASAT yield is thus set by the localization performance of the network more than by its range.

\begin{table}[!htb]
\centering
\renewcommand\arraystretch{1.15}
\setlength{\tabcolsep}{0.22cm}
\caption{Expected number of GW events per year for ULTRASAT. \emph{Selected}: events for which the scheduler finds a plan with $P_\mathrm{obj} \geq 0.1$. \emph{Detected}: expected number of kilonovae recovered, i.e.\ the sum of $P_\mathrm{det}^\mathrm{known}$ over the selected events. $\lambda$ is the expected count at the median merger rate of 68\,$\mathrm{Gpc^{-3}\,yr^{-1}}$, from the GWTC-5.0 pixelpop model. The range is the 90\% credible interval, which includes both the merger-rate uncertainty and Poisson fluctuations. The O5 total rows combine O5a, O5b, O5c. The merger-rate prior is a single astrophysical rate shared by those runs, so its uncertainty is fully correlated across them: the aggregate adds the expected counts, $\lambda_\mathrm{tot} = \sum_r \lambda_r$, and its interval is re-derived from $\ln \lambda_\mathrm{tot}$ at the same prior width. Medians are not additive and must not be summed.}
\label{tab:ultrasat-geodesic-selected-detected-1yr}
\begin{tabular}{llcccc}
\toprule
 & & \multicolumn{2}{c}{Selected} & \multicolumn{2}{c}{Detected} \\
\cmidrule(lr){3-4} \cmidrule(lr){5-6}
Run & Source & $\lambda$ & 90\% CI & $\lambda$ & 90\% CI \\
\midrule
\multirow{3}{*}{O5a} & BNS  & 1.99 & $1^{+3}_{-1}$ & 0.85 & $0^{+2}_{-0}$ \\
                     & NSBH & 2.30 & $2^{+4}_{-2}$ & 0.73 & $0^{+2}_{-0}$ \\
                     & All  & 4.29 & $4^{+6}_{-3}$ & 1.57 & $1^{+3}_{-1}$ \\
\midrule
\multirow{3}{*}{O5b} & BNS  & 2.34 & $2^{+4}_{-2}$ & 0.99 & $0^{+2}_{-0}$ \\
                     & NSBH & 3.02 & $2^{+4}_{-2}$ & 1.08 & $0^{+2}_{-0}$ \\
                     & All  & 5.36 & $5^{+7}_{-4}$ & 2.07 & $1^{+4}_{-1}$ \\
\midrule
\multirow{3}{*}{O5c} & BNS  & 2.62 & $2^{+4}_{-2}$ & 1.07 & $0^{+2}_{-0}$ \\
                     & NSBH & 3.88 & $3^{+5}_{-3}$ & 1.61 & $1^{+3}_{-1}$ \\
                     & All  & 6.49 & $6^{+8}_{-5}$ & 2.67 & $2^{+4}_{-2}$ \\
\midrule
\multirow{3}{*}{O5 total} & BNS  & 6.95 & $6^{+8}_{-5}$ & 2.90 & $2^{+4}_{-2}$ \\
                          & NSBH & 9.20 & $9^{+10}_{-6}$ & 3.41 & $3^{+5}_{-3}$ \\
                          & All  & 16.15 & $16^{+16}_{-9}$ & 6.31 & $6^{+8}_{-4}$ \\
\bottomrule
\end{tabular}
\end{table}

\section{Discussion}
\label{sec:discussion}

\subsection{ULTRASAT and UVEX}
\label{subsec:uvex}

ULTRASAT and UVEX sit at two ends of the same trade-off. ULTRASAT images $204\,\mathrm{deg}^2$ at a time and reaches 22.5\,AB\,mag in 900\,s in a single NUV band. UVEX covers $12.25\,\mathrm{deg}^2$, 16.6 times less, but reaches about 24.5\,AB\,mag in the same time, observes in two bands, and carries a long-slit spectrograph \citep{kulkarni2023scienceultravioletexploreruvex, Singer_2025}.

To compare the two missions on equal terms, we schedule UVEX with the configuration of Table~\ref{tab:ultrasat-config}. The events, the observing window, the two visits, the SNR threshold, and the solver limits are the same. The source is also the same. Integrating the 8900\,K blackbody, normalized to $M_\mathrm{AB}=-16$ in the ULTRASAT band, through the UVEX NUV throughput gives $M_\mathrm{AB}=-15.6$, which we adopt as the UVEX mean with the same 1.3\,mag dispersion. \citet{Singer_2025} adopted $\mathcal{N}(-12.4, 1.3)$, a shorter computation time, and the GWTC-3 population model \citep{GWTC-3_2023, Kiendrebeogo_2023}, whereas we use a different GW population (\texttt{PixelPop} from GWTC-5; \citealt{gwtc5_population}), so their counts are not directly comparable with ours.

We also apply the 15-min latency of ULTRASAT to UVEX, so that the comparison isolates the field of view and the depth. The UVEX target-of-opportunity (ToO) strategy described by \citet{Criswell_2025} assumes an average response time of less than 3\,hr after the GW trigger. This operational constraint is not explicitly included in our simulations, which instead adopt a 15-min latency for both missions. Therefore, the UVEX advantage reported here should be interpreted as a comparison under identical latency assumptions, rather than as a prediction of its operational performance.

Table~\ref{tab:mission-comparison} summarizes the result. Over O5, UVEX selects 23.2 events and detects 9.64 kilonovae, against 16.15 and 6.31 for ULTRASAT. The ratio of detections is 1.6, 1.4, and 1.6 in O5a, O5b, and O5c, and 1.5 over O5. Because both missions follow the same events, the merger-rate uncertainty cancels in this ratio. UVEX also converts a larger fraction of its selected events into detections in O5a and O5c, 45\% and 43\% against 37\% and 41\%, while the two are close in O5b, 37\% against 39\%.

\begin{table}[!htb]
\centering
\renewcommand\arraystretch{1.15}
\setlength{\tabcolsep}{0.14cm}
\caption{ULTRASAT (geodesic grid) and UVEX under identical scheduling
assumptions: the same simulated events, the same kilonova integrated through
each mission's NUV band, SNR\,$=5$, 2 visits, observations between
15\,min and 6\,hr after the merger. Events are
drawn from the GWTC-5.0 pixelpop model, whose median total CBC merger rate is
68\,$\mathrm{Gpc^{-3}\,yr^{-1}}$. All values are expected numbers
per year, $\lambda$, at that rate; the 90\% credible intervals are given in
Tables~\ref{tab:ultrasat-geodesic-selected-detected-1yr}
and~\ref{tab:uvex-selected-detected-1yr}. \emph{GW}: BNS and NSBH detections.
\emph{Sel.}: selected events; \emph{Det.}: detected kilonovae.
\emph{Ratio}: UVEX over ULTRASAT detected counts. Because both missions follow
the same events, the merger-rate uncertainty cancels in this ratio.}
\label{tab:mission-comparison}
\begin{tabular}{lcccccc}
\toprule
 & & \multicolumn{2}{c}{ULTRASAT} & \multicolumn{2}{c}{UVEX} & \\
\cmidrule(lr){3-4} \cmidrule(lr){5-6}
Run & GW & Sel. & Det. & Sel. & Det. & Ratio \\
\midrule
O5a & 14.0 & 4.29 & 1.57 & 5.52 & 2.48 & 1.6 \\
O5b & 22.4 & 5.36 & 2.07 & 7.77 & 2.89 & 1.4 \\
O5c & 26.8 & 6.49 & 2.67 & 9.89 & 4.26 & 1.6 \\
\midrule
O5 total & 63.1 & 16.15 & 6.31 & 23.18 & 9.64 & 1.5 \\
\bottomrule
\end{tabular}
\end{table}

\begin{figure}[!htb]
    \centering
    \includegraphics[width=0.47\textwidth]{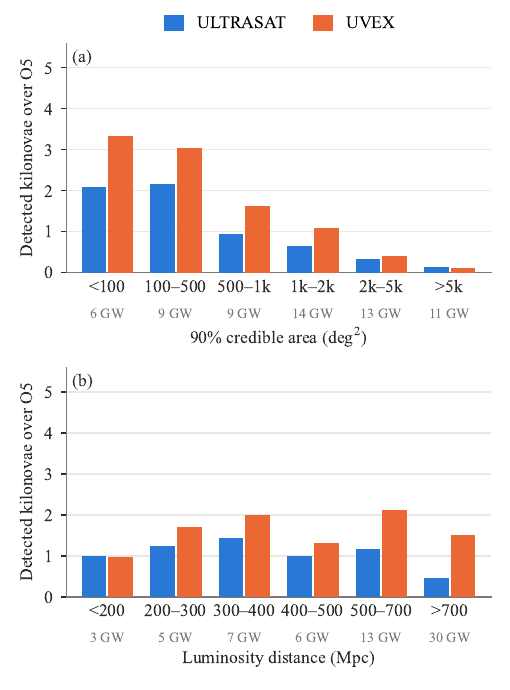}
    \caption{Expected number of kilonovae detected over O5 by ULTRASAT (generic grid) and UVEX, under the identical assumptions of Table~\ref{tab:ultrasat-config}, as a function of (a) the 90\% credible area and (b) the luminosity distance of the GW event. The grey label under each bin gives the expected number of BNS and NSBH GW detections in that bin over O5.}
    \label{fig:det-bins}
\end{figure}

Figure~\ref{fig:det-bins} shows where the difference comes from. Below $500\,\mathrm{deg}^2$, UVEX detects 6.4 kilonovae over O5 and ULTRASAT 4.3. Beyond 700\,Mpc, UVEX detects 1.5 and ULTRASAT 0.5. For the largest localizations, the two missions are equivalent. Above $2000\,\mathrm{deg}^2$, a class that holds 39\% of the GW events, ULTRASAT detects 0.47 kilonovae over O5 and UVEX 0.52. The wide field of ULTRASAT lets it tile these localizations, but not to the depth needed at their typical distances. The same holds for the nearest events. Within 200\,Mpc, the two missions detect 1.0 kilonovae. The advantage of UVEX is therefore its depth, which matters most for compact localizations and distant sources.

The two missions are also partly complementary. ULTRASAT selects 1.5 events over O5 that UVEX does not, with 0.3 expected detections and a median localization area of $1732\,\mathrm{deg}^2$. If both missions were available and each event were followed by the mission with the higher detection probability, the O5 yield would reach 11.7 kilonovae, 21\% above UVEX alone. The order in which the two missions become available matters more.

The two designs also serve different stages of the follow-up. ULTRASAT can respond within 15\,min and cover the localization while the counterpart is still in its early phase. Once a candidate is found, UVEX and ground-based optical and infrared facilities can reach fainter limits, measure a UV colour, and obtain spectra. This sequence requires an ULTRASAT alert stream that is public and fast, as planned in the mission design \citep{shvartzvald2023ultrasat}, and a list of candidates short enough to be followed. We do not model the contamination by unrelated UV transients (Section~\ref{subsec:limitations}).

\subsection{UV Follow-up after Swift}
\label{subsec:post-swift}

Rapid UV follow-up of transients has relied for more than two decades on the UV/Optical Telescope aboard the Neil Gehrels Swift Observatory (\emph{Swift}; \citealt{Gehrels_2004}). The orbit of \emph{Swift} decayed faster than expected during the 2024 solar maximum. A commercial reboost attempt was abandoned in August 2026, and re-entry is expected during 2026.\footnote{\scriptsize\url{https://swift.gsfc.nasa.gov/docs/swift/news/}}  The Intermediate Run 1 (IR1), a six-month observing run targeting a mid-January 2027 start,\footnote{\scriptsize\url{https://observing.docs.ligo.org/plan/}} and O5 will therefore be the first observing periods without \emph{Swift} as a rapid-response UV facility.

ULTRASAT does not replace \emph{Swift}. It has no X-ray or gamma-ray instrument and observes in a single NUV band rather than the six UVOT filters, so simultaneous UV and X-ray observations from the same spacecraft will no longer be available. ULTRASAT provides a different capability, the rapid imaging of a large GW localization with a field of view far larger than that of UVOT. UVEX will later add FUV coverage and UV spectroscopy.

\subsection{Limitations}
\label{subsec:limitations}

\textbf{Kilonova model}---We describe the counterpart with a single absolute-magnitude distribution, $\mathcal{N}(-16,1.3)$, independent of the binary parameters, the viewing angle, and time. Real UV light curves evolve over hours and depend on the ejecta composition and on the presence of shock-powered emission \citep{Piro_2018, Arcavi_2018, Metzger_2019}. A time-dependent model would reduce the value of observations taken late in the 6-hr window and would change the balance between the number of fields and the exposure time per field. The 1.3\,mag scatter captures some of the source diversity but does not replace a light-curve model.

\textbf{NSBH counterparts}---We assign NSBH systems the same KN luminosity distribution as BNS systems. Many NSBH systems are not expected to disrupt the neutron star and would produce no luminous KN. This assumption matters here, because NSBH systems make up about 70\% of the GW events of the \texttt{PixelPop} population and provide 3.41 of the 6.31 ULTRASAT detections over O5. The BNS part of the yield, 2.90 detections, is therefore the more robust one. We do not test whether the neutron star is disrupted, although the simulated masses and spins would allow it, so the NSBH part of the yield is an upper limit.

\textbf{Solver convergence}---CPLEX reached the 6-hr limit before proving optimality for 31\% of the events with ULTRASAT and 42\% with UVEX. These events carry 82\% and 77\% of the detections. The quoted yields are therefore lower bounds on what the scheduler can achieve. The lower bound is tighter for ULTRASAT. For selected events stopped by the time limit, the median gap between the plan and the bound proven by CPLEX is 20\% of the objective with ULTRASAT and 38\% with UVEX. Longer computations would therefore probably benefit UVEX more than ULTRASAT. In this respect the ratio of 1.5 is conservative, while the equal response time adopted in Section~\ref{subsec:uvex} favours UVEX. Conversely, 6\,hr of computation exceeds what is available in operations, where the plan must be ready before observations start, so our yields describe near-optimal plans rather than plans computed in real time.

\textbf{Detection metric}---$P_\mathrm{det}^\mathrm{known}$ uses the longest observation covering the source, whereas the SNR threshold assumes a detection in both visits. Requiring both visits would evaluate Eq.~(\ref{eq:pdet-known}) at the shallower of the two limiting magnitudes and would lower the detected counts of both missions.

\textbf{Contamination}---A UV survey of several thousand square degrees contains unrelated variable sources. We do not estimate how many candidates would need follow-up, or how many would survive candidate-selection cuts. Our detection statistic only asks whether the KN is brighter than the limiting magnitude, not whether it can be identified among other transients.

\textbf{Stray light}---The Earthshine model is calibrated against \textit{HST} measurements in low Earth orbit, where the Earth subtends a much larger solid angle than from geostationary orbit. We approximate the off-axis response with a power law rather than a ray-traced optical model, and the absolute normalization rests on the single stray-light allocation of the ULTRASAT noise budget. The Sun is treated as a point source, which gives a sharp terminator, whereas the penumbra extends over about 3\% of the Earth's angular radius at geostationary distance.

\textbf{Orbit and operations}---The spacecraft ephemeris is represented by the GOES-17 orbit. Both the Cerenkov and Earthshine terms depend on the spacecraft and illumination geometry, and a different operational orbit could change them. We also assume that the observatory is always available and responds within 15\,min.

\textbf{GW population}---The rates rest on the \emph{GWTC-5.0} \texttt{PixelPop} model and its merger-rate posterior \citep{gwtc5_population}. The BNS rate is still constrained by only two events, which explains the broad intervals. The simulated events follow a single population model, so the intervals do not include the uncertainty on the shape of the mass distribution and underestimate the BNS rate uncertainty. A different population would change both the set of simulated events and the normalization of the rates.

\section{Conclusion}
\label{sec:conclusion}

We have implemented ULTRASAT in \texttt{M\textsuperscript{4}OPT} and used it to forecast rapid UV follow-up of simulated O5 GW events. The calculation includes the ULTRASAT field of view, pointing and slew constraints, the geostationary orbit, and a background model with zodiacal light, Galactic emission and extinction, Earthshine, and Cerenkov emission from trapped electrons.

For a kilonova population with a mean absolute magnitude of $-16$ and a dispersion of 1.3\,mag, our simulations select 4.3--6.5 events per year and give an expected $\lambda=1.57$, 2.07, and 2.67 detected kilonovae per year in O5a, O5b, and O5c, about 6 over O5, assuming one year per sub-period. Both the distance and the localization area limit the yield. Most detections come from localizations below $500\,\mathrm{deg}^2$, and localizations above $2000\,\mathrm{deg}^2$ contribute almost nothing despite the wide field. The yield grows more slowly than the GW sample, because the improvement of the network adds distant events without improving their localization.

The yields are robust to the GW detection criterion. Raising the network SNR threshold from 8 to 10 removes more than half of the GW sample but only about a fifth of the kilonovae.

Under identical assumptions, UVEX detects 1.5 times more kilonovae than ULTRASAT, through its greater depth for compact localizations and distant events. The two missions perform alike for the largest localizations and are partly complementary. ULTRASAT would provide the only rapid UV coverage of GW localizations before UVEX is launched.

\section*{DATA AVAILABILITY}
All data products and code used in this work are publicly available.

\begin{itemize}
\item Simulated O5 BNS and NSBH detections and their sky localizations (\texttt{PixelPop}): \url{https://doi.org/10.5281/zenodo.22555949}
\item \texttt{M\textsuperscript{4}OPT} scheduler, version 4.0.1, including the ULTRASAT mission model, the generic grid of pointings, and the Earthshine and Cerenkov background models developed for this work: \url{https://github.com/m4opt/m4opt/releases/tag/v4.0.1}
\item Python interface to the AE8/AP8 radiation-belt models: \url{https://github.com/m4opt/aep8}
\item Original \textsc{Maat}v2 MATLAB implementation of the Cerenkov background: \url{https://github.com/EranOfek/AstroPack}

\item Workflow used to run \texttt{M\textsuperscript{4}OPT} on the simulated events and to post-process the plans, and the script that produces the numbers, Table~\ref{tab:mission-comparison}, and Figure~\ref{fig:det-bins} of this paper: \url{https://github.com/weizmannk/ultrasat-gw-followup}

\end{itemize}

\section*{Acknowledgements} 

R.W.K and F.S acknowledge ANR (French National Research Agency) for its support of the project "Multi-messenger observations of the Transient Sky (MOTS)" no. ANR-22-CE31-0012.
F.S acknowledges support from the ACME project funded through the European Union’s Horizon Europe Research and Innovation program under Grant Agreement No. 101131928. 

M.W.C acknowledge the support from the National Science Foundation with grant numbers  PHY-2308862 and PHY-2117997. 
F.N acknowledges support by the Barrande fellowship programme.

The authors are very grateful to Sushant Sharma Chaudhary for her review on behalf of P\&P, which has been useful  in the improving of this paper.
 
We acknowledge the International Gravitational-wave Network (IGWN) Computing Grid (CIT, LHO, LLO) for providing resources to realize our simulations.
This research used resources of the National Energy Research Scientific Computing Center (NERSC), a U.S. Department of Energy Office of Science User Facility operated under contract No. DE-AC02-05CH11231 under project ``Toward a complete catalog of variable sources to support efficient searches for compact binary mergers and their products.''
This work used the Advanced Cyberinfrastructure Coordination Ecosystem: Services \& Support (ACCESS). This work used the Extreme Science and Engineering Discovery Environment (XSEDE) COMET at SDSU through allocation AST200016 and AST200029. 
This material is based upon work supported by NSF's LIGO Laboratory, which is a major facility fully funded by the National Science Foundation



\bibliographystyle{aasjournal}
\bibliography{references} 

\clearpage
\appendix

\section{Cerenkov Radiation Background Model}
\label{sec:appendix-cerenkov}

Cerenkov radiation is produced when a charged particle crosses a medium faster than the local phase velocity of light, $v>c/n$. In geostationary orbit, the relevant particles are electrons trapped in the Earth's radiation belts, and the relevant medium is the fused-silica optics of ULTRASAT. The photon yield per unit path length and wavelength is given by the Frank--Tamm relation \citep{Frank:1937fk},
\begin{equation}
    \frac{d^2N}{dx\,d\lambda} =
    \frac{2\pi\alpha}{\lambda^2}
    \left(1 - \frac{1}{n^2\beta^2}\right),
    \label{eq:frank-tamm}
\end{equation}
where $\alpha$ is the fine-structure constant, $n$ the refractive index, and $\beta=v/c$. We apply a geometric suppression factor of 21, which accounts for the optical baffle and for the solid angle accepted by the flat entrance surface.

\begin{figure}[!htb]
    \centering
    \includegraphics[width=0.48\textwidth]{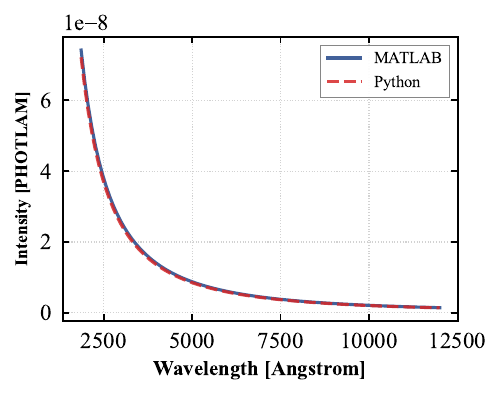}
    \caption{Cerenkov spectral intensity against wavelength at the 95th percentile of the daily maximum trapped electron flux of the AE9 model. The Python implementation in \texttt{M\textsuperscript{4}OPT} reproduces the original \textsc{Maat}v2 MATLAB output.}
    \label{fig:matlab-python_cerenckov}
\end{figure}

We compute the spectral intensity with the \textsc{Maat}v2 package\footnote{\url{https://github.com/EranOfek/AstroPack}} \citep{Ofek_2014, 2018PASP..130g5002S, Ofek_2019}. The original implementation is written in MATLAB. We translated it to Python and incorporated it into \texttt{M\textsuperscript{4}OPT}. Figure~\ref{fig:matlab-python_cerenckov} compares the two implementations at the 95th percentile of the daily maximum electron flux, and they agree.

The two radiation-belt models used here serve different purposes. The validation against the MATLAB implementation uses AE9 \citep{2013SSRv..179..579G}, because the original \textsc{Maat}v2 calculation uses AE9 and the comparison requires identical particle inputs. The background used by the scheduler is based on AE8 \citep{490889}, accessed through the open-source interface.\footnote{\url{https://github.com/m4opt/aep8}} We adopt AE8 for the production calculation because it can be distributed openly, which makes the results reproducible; AE9 requires a restricted licence. \citet{shvartzvald2023ultrasat} used AE9 at the 75th percentile.

\begin{figure}[!htb]
    \centering
    \includegraphics[width=0.48\textwidth]{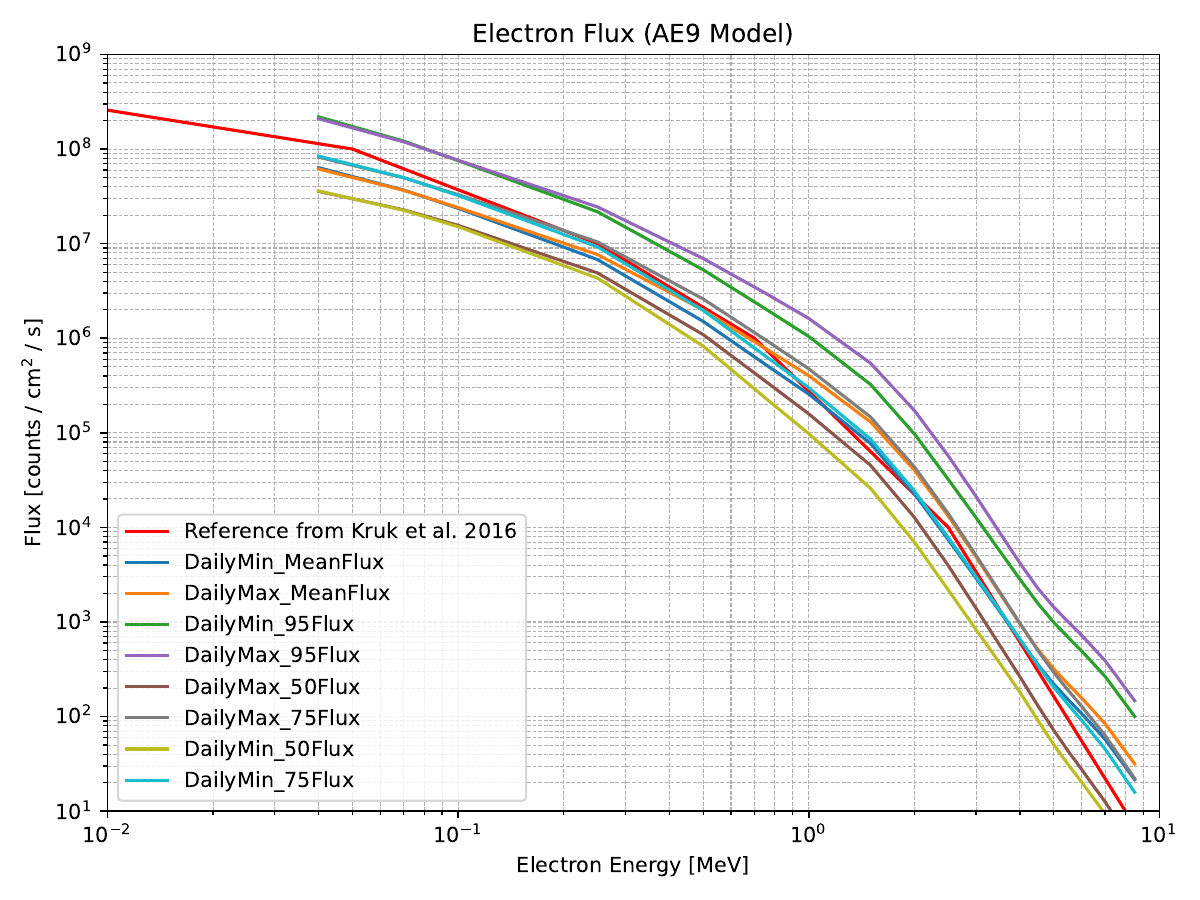}
    \caption{Trapped electron flux in geostationary orbit from the AE9 model, showing the daily mean and selected quantiles as a function of electron energy.}
    \label{fig:AE9-model}
\end{figure}

Figure~\ref{fig:AE9-model} shows the AE9 electron flux as a function of kinetic energy, which is consistent with the geostationary radiation environment reported by \citet{Kruk_2016}.

\begin{figure*}[!ht]
    \centering
    \includegraphics[width=0.5\textwidth]{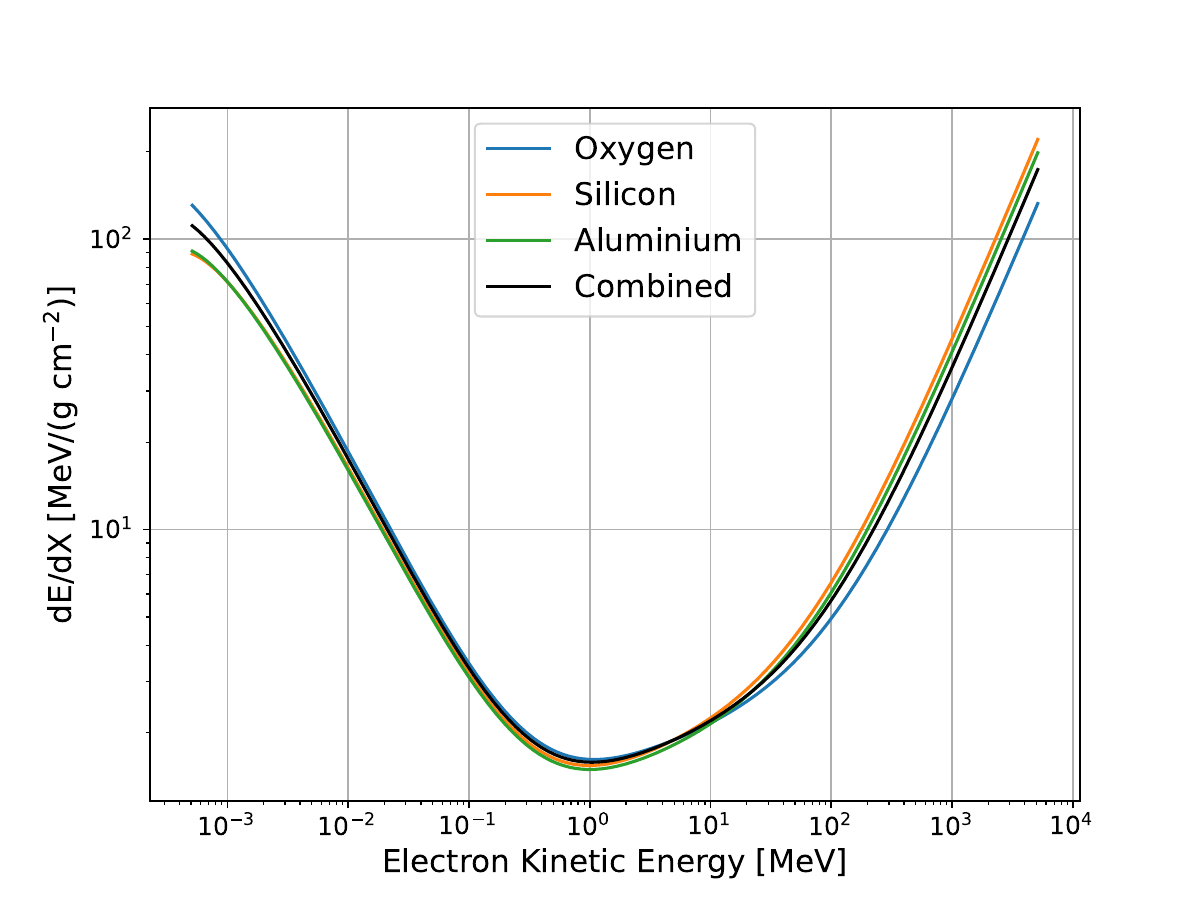}
    \includegraphics[width=0.482\textwidth]{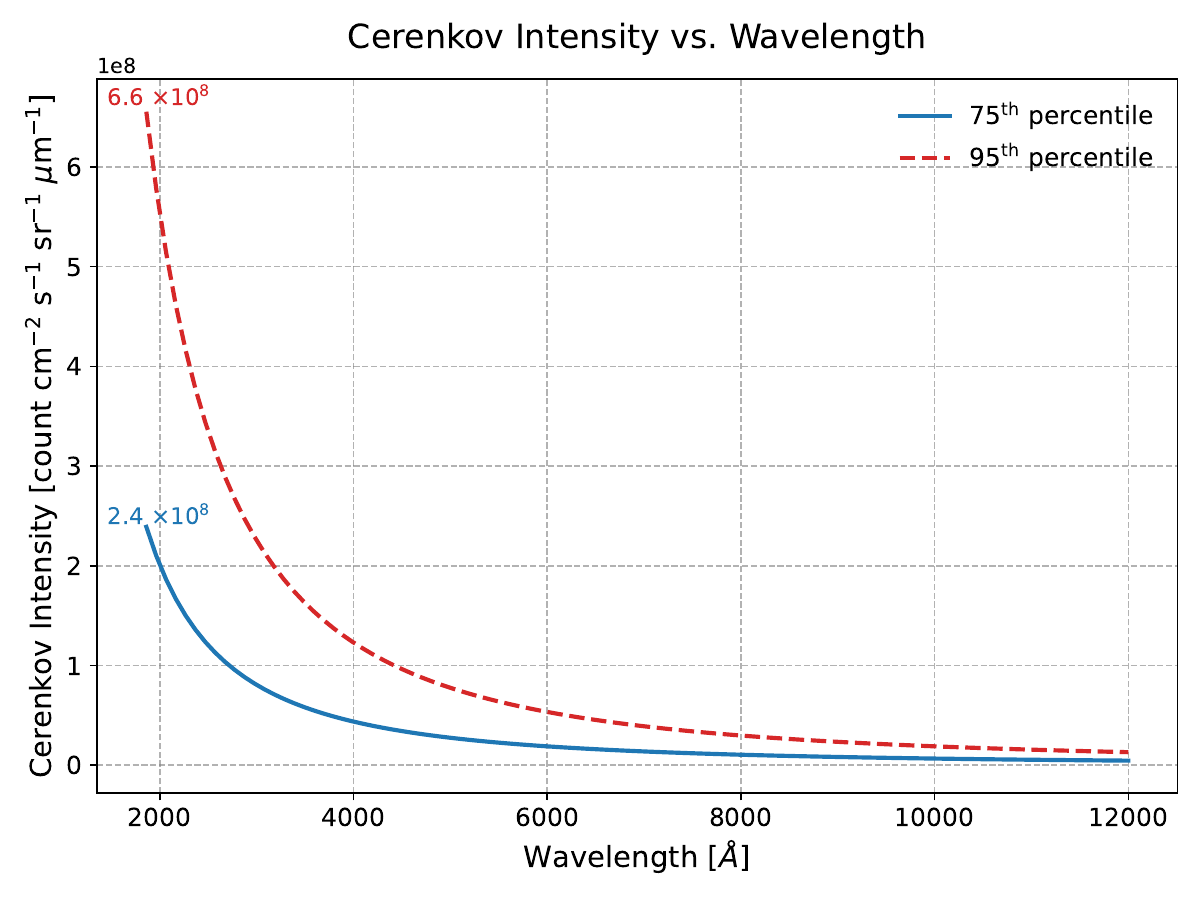}
    \caption{\textbf{(a)} Energy loss per unit mass ($dE/dX$) against electron kinetic energy, for O, Si, and Al individually and for fused silica (SiO$_2$) and sapphire (Al$_2$O$_3$). \textbf{(b)} Cerenkov spectral intensity at the 75th and 95th percentiles of the daily maximum trapped electron flux of the AE9 model.}
    \label{fig:cerenkov-background}
\end{figure*}

The energy loss per unit mass is computed with the Bethe--Bloch formalism for fused silica (SiO$_2$, \texttt{Suprasil 2A}) and sapphire (Al$_2$O$_3$), with the contributions of Si, O, and Al treated separately. Figure~\ref{fig:cerenkov-background}(a) shows the energy loss as a function of electron kinetic energy. Figure~\ref{fig:cerenkov-background}(b) shows the Cerenkov spectral intensity at the 75th and 95th percentiles of the AE9 flux, with peak intensities of $2.39\times10^8$ and $6.6\times10^8$ counts\,cm$^{-2}$\,s$^{-1}$\,sr$^{-1}$\,$\mu$m$^{-1}$. AE9 is shown here for consistency with the validation and with \citet{shvartzvald2023ultrasat}; the scheduler uses AE8. Integrated over the ULTRASAT band, the Cerenkov contribution is about half the zodiacal-light background. It is not dominant, but it is not negligible.

\section{Expected Rates for UVEX}
\label{sec:appendix-tables}

Table~\ref{tab:uvex-selected-detected-1yr} gives the selected and detected counts per source class for UVEX (Section~\ref{subsec:uvex}), in the same format as Table~\ref{tab:ultrasat-geodesic-selected-detected-1yr}.

\begin{table}[!htb]
\centering
\renewcommand\arraystretch{1.15}
\setlength{\tabcolsep}{0.22cm}
\caption{Expected number of GW events per year for UVEX. \emph{Selected}: events for which the scheduler finds a plan with $P_\mathrm{obj} \geq 0.1$. \emph{Detected}: expected number of kilonovae recovered, i.e.\ the sum of $P_\mathrm{det}^\mathrm{known}$ over the selected events. $\lambda$ is the expected count at the median merger rate of 68\,$\mathrm{Gpc^{-3}\,yr^{-1}}$, from the GWTC-5.0 pixelpop model. The range is the 90\% credible interval, which includes both the merger-rate uncertainty and Poisson fluctuations. The O5 total rows combine O5a, O5b, O5c. The merger-rate prior is a single astrophysical rate shared by those runs, so its uncertainty is fully correlated across them: the aggregate adds the expected counts, $\lambda_\mathrm{tot} = \sum_r \lambda_r$, and its interval is re-derived from $\ln \lambda_\mathrm{tot}$ at the same prior width. Medians are not additive and must not be summed.}
\label{tab:uvex-selected-detected-1yr}
\begin{tabular}{llcccc}
\toprule
 & & \multicolumn{2}{c}{Selected} & \multicolumn{2}{c}{Detected} \\
\cmidrule(lr){3-4} \cmidrule(lr){5-6}
Run & Source & $\lambda$ & 90\% CI & $\lambda$ & 90\% CI \\
\midrule
\multirow{3}{*}{O5a} & BNS  & 2.36 & $2^{+4}_{-2}$ & 1.18 & $1^{+3}_{-1}$ \\
                     & NSBH & 3.17 & $3^{+5}_{-3}$ & 1.30 & $1^{+3}_{-1}$ \\
                     & All  & 5.52 & $5^{+7}_{-4}$ & 2.48 & $2^{+4}_{-2}$ \\
\midrule
\multirow{3}{*}{O5b} & BNS  & 3.48 & $3^{+5}_{-3}$ & 1.36 & $1^{+3}_{-1}$ \\
                     & NSBH & 4.29 & $4^{+6}_{-3}$ & 1.53 & $1^{+3}_{-1}$ \\
                     & All  & 7.77 & $7^{+9}_{-5}$ & 2.89 & $2^{+4}_{-2}$ \\
\midrule
\multirow{3}{*}{O5c} & BNS  & 3.33 & $3^{+5}_{-3}$ & 1.44 & $1^{+3}_{-1}$ \\
                     & NSBH & 6.56 & $6^{+8}_{-5}$ & 2.82 & $2^{+4}_{-2}$ \\
                     & All  & 9.89 & $9^{+11}_{-6}$ & 4.26 & $4^{+6}_{-3}$ \\
\midrule
\multirow{3}{*}{O5 total} & BNS  & 9.16 & $9^{+10}_{-6}$ & 3.98 & $3^{+5}_{-3}$ \\
                          & NSBH & 14.02 & $13^{+14}_{-8}$ & 5.66 & $5^{+7}_{-4}$ \\
                          & All  & 23.18 & $23^{+23}_{-13}$ & 9.64 & $9^{+11}_{-6}$ \\
\bottomrule
\end{tabular}
\end{table}

\pagebreak
\newpage

\section{Simulated GW Event Selection for O5b}
\label{sec:appendix-O5b}
In O5b the LIGO ranges increase while the Virgo range is unchanged, so the additional events lie at larger distances without a better localization (Section~\ref{subsec:rates}), and the number of selected events grows more slowly than the GW sample. In O5b and O5c, some events are selected beyond the dashed boundary. The boundary assumes the mean kilonova magnitude at the event distance and a uniform probability over the 90\% area, whereas the scheduler uses the full distance posterior, the 1.3\,mag dispersion of the kilonova magnitude, and the actual probability map. A plan can therefore reach $P_\mathrm{obj}\geq0.1$ when part of the distance posterior lies closer than the boundary, when the kilonova is brighter than the mean, or when most of the probability lies in a small part of the 90\% area.

\begin{figure*}[!htb]
    \centering
    \includegraphics[width=0.7\textwidth]{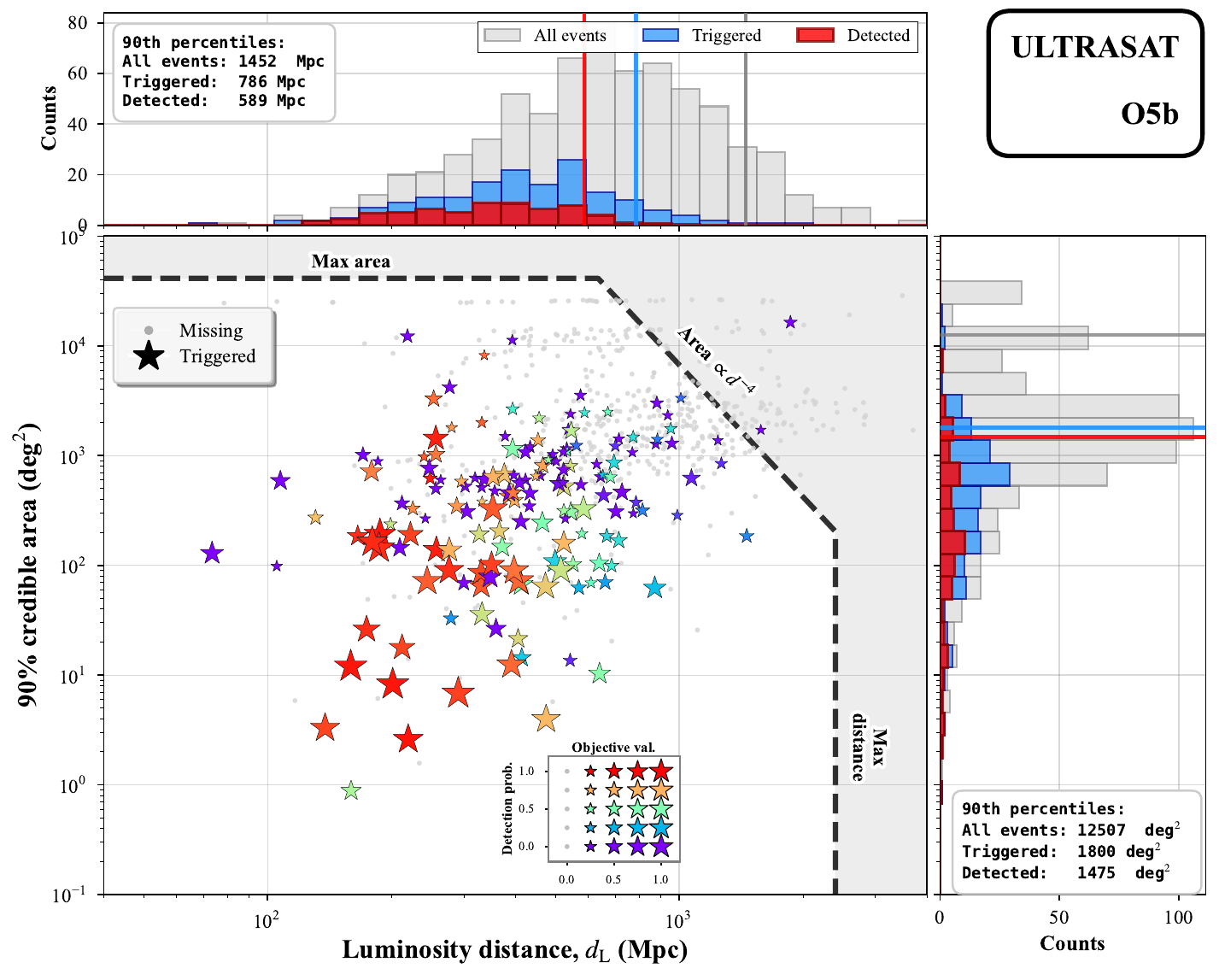}
    \caption{Same as Figure~\ref{fig:ultrasat_geodesic_event-selection-O5a}, for O5b.}
    \label{fig:ultrasat_geodesic_event-selection-O5b}
\end{figure*}

\section{Simulated GW Event Selection for O5c}
\label{sec:appendix-O5c}
The same remarks as in Appendix~\ref{sec:appendix-O5b} apply to O5c, where the improved Virgo range reduces the localization areas.

\begin{figure*}[!htb]
    \centering
    \includegraphics[width=0.7\textwidth]{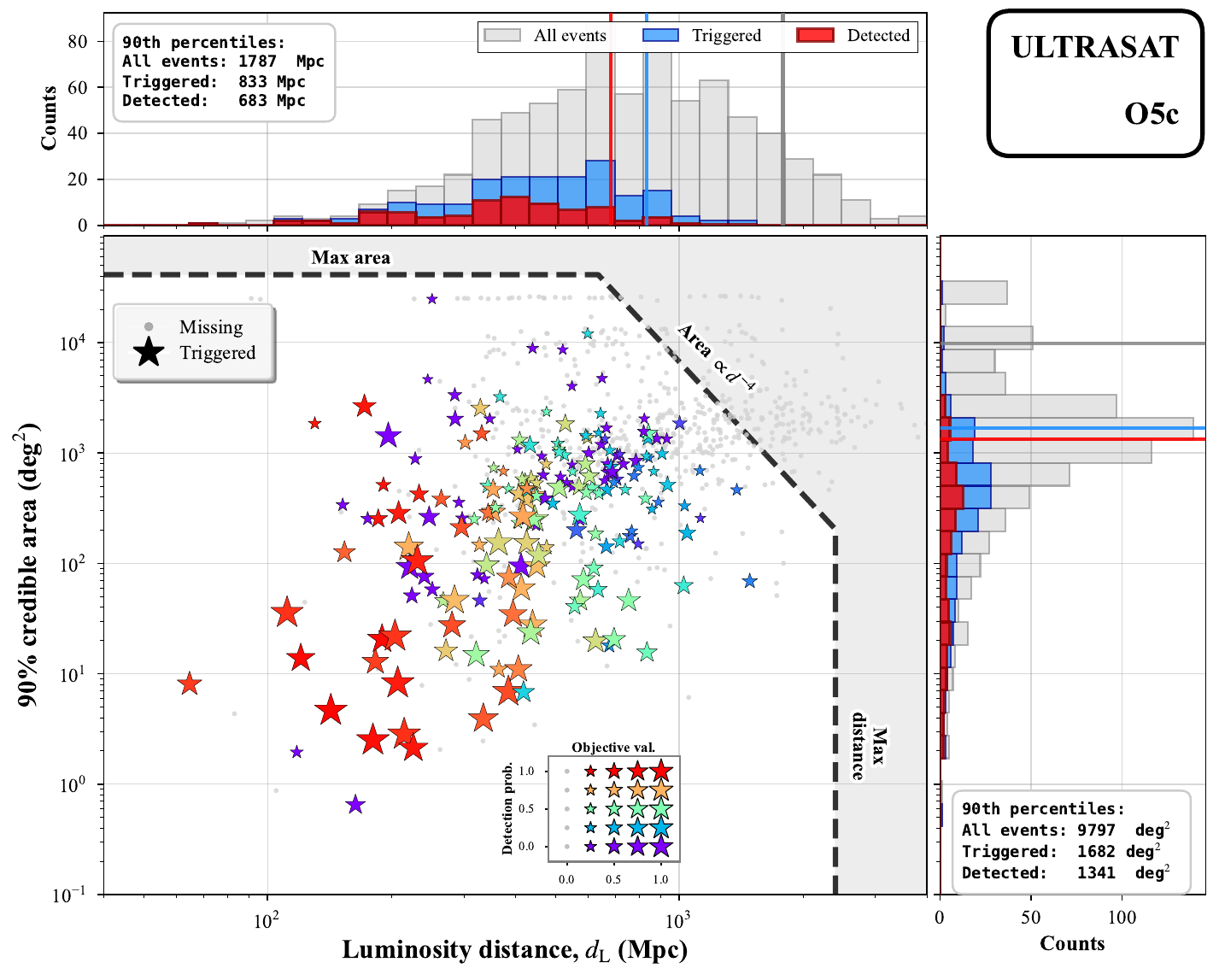}
    \caption{Same as Figure~\ref{fig:ultrasat_geodesic_event-selection-O5a}, for O5c.}
    \label{fig:ultrasat_geodesic_event-selection-O5c}
\end{figure*}

\label{lastpage}
 \end{document}